\documentclass{article}
\usepackage[utf8]{inputenc}
\usepackage{authblk}
\usepackage{graphicx}
\graphicspath{{noiseimages/}}
\usepackage{xcolor}
\usepackage[T1]{fontenc}
\usepackage{tikz}
\usepackage{cite}
\usepackage{multirow}
\usepackage{pgfplots}
\usepackage{mathrsfs}

\graphicspath{{figures/}}

\usepackage{fancyhdr} 
\pgfplotsset{compat=1.7}
\usetikzlibrary{intersections, pgfplots.fillbetween}
\usetikzlibrary{decorations.pathmorphing}
\usetikzlibrary{arrows.meta}
\usepackage[mode=buildnew]{standalone}
\usepackage[toc,page]{appendix}
\usepackage{amsmath}
\usepackage{physics}
\usepackage{amssymb}
\usepackage{mathtools}
\usepackage{bm}
\usepackage{float}
\usepackage{comment}
\usepackage{a4wide}
\usepackage[english]{babel}
\usepackage{hyperref}
\definecolor{urlcolor}{HTML}{990000}
\definecolor{linkcolor}{HTML}{005F5F}
\hypersetup{pdfstartview=FitH,  linkcolor=linkcolor,urlcolor=urlcolor, colorlinks=true,citecolor=blue}
\usepackage[page]{appendix}

\usepackage[english]{babel}
\usepackage{hyperref}
\usepackage[T1]{fontenc}
\usepackage[utf8]{inputenc}

\newcommand\beq{\begin{equation}}
\newcommand\eeq{\end{equation}}

\author[1]{K. A. Kazarnovskii\footnote{\tt kazarnovskiy.ka@phystech.edu}}
\author[1]{Damir~Sadekov\footnote{\tt sadekov.di@phystech.edu}}
\affil[1]{\itshape Institutskii per, 9, Moscow Institute of Physics and Technology, 141700, Dolgoprudny, Russia}
\title{\textcolor{black}{Secular growth beyond de Sitter inflation}}
\begin{document}

\numberwithin{equation}{section}

\maketitle

\begin{abstract}
We study one-loop infrared corrections in a light scalar field theory with cubic self-interaction on a background that evolves from an asymptotically Minkowski past to power-law inflation. We examine the equal-time Keldysh propagator and the three-point function during the curvature-dominated stage, and assess the validity of the mode approximation used in the loop calculation.
\end{abstract}

\section{Introduction}
Secular growth of loop corrections in the early Universe has attracted considerable attention. Several distinct secular effects arise in exact de Sitter space~\cite{AkhmedovMoschellaPopov2019}, which is the main object of these studies as a natural model of inflation. In this background, loop integrals for massless fields exhibit infrared growth that require a separate treatment~\cite{FordParker1977}. Another important feature is the secular growth of loop corrections for fields of arbitrary mass. This growth may substantially change the state of matter and make it necessary to take into account the backreaction of the energy-momentum tensor on the gravitational background \cite{Akhmedov:2013vka, AkhmedovMoschellaPopov2019}.

For massive $\varphi^3$ scalar field theory in de Sitter space, one-loop ``sunset'' diagrams give a contribution to the Keldysh propagator that grows logarithmically in conformal time with respect to the tree-level propagator, or, equivalently, linearly in the proper time of an inertial observer~\cite{KrotovPolyakov2011,Akhmedov2012}:
\begin{equation}
    \Delta G_K \sim \lambda^2 \log(p\eta)\, G_K^{0} \sim \lambda^2\, t\, G_K^{0} ,
\end{equation}
at least in states that are not strong enough excitations over the Bunch--Davies state. An important role in this behaviour seems to be played by the dilatation transformation from the isometry group of de Sitter space explicitly seen in the expanding Poincar\'e patch, $p\rightarrow s\,p$, $\eta\rightarrow \eta/s$. It implies that all modes $p$ undergo the same evolution, shifted uniformly in the number of e-folds. It is therefore natural to expect the corrections to accumulate in proportion to the number of e-folds, i.e.\ to the time $t$ measured in units of the constant de Sitter Hubble rate. A curious feature is that such a logarithmic growth does not produce an additional enhancement in loops of more complicated topology, such as ``bubble inside a bubble'' \cite{AkhmedovLapushkinSadekov2025}. As a result, the Dyson--Schwinger-type equation that resums the leading corrections becomes a linear integro-differential equation. Even so, its solutions for the exact Keldysh propagator strongly modify the tree-level one, at least for moderate perturbations over the Bunch--Davies state. However, such an equation cannot lead to solutions that ``explode'' in finite time, nor does it produce large corrections to the energy-momentum tensor. Hence, at least in the Poincar\'e patch and for small perturbations over the Bunch--Davies state and large enough mass of the field, the backreaction of quantum fluctuations on gravity does not appear to be dramatic. For fields in the principal series, a kinetic description has also been obtained from the Dyson--Schwinger equation~\cite{AkhmedovBurda2012}. Explosive solutions have been discussed for other choices of initial state and/or patches~\cite{Polyakov2010,AkhmedovGlobal2013}.

In this respect, it is very interesting to look at various deviations from this idealized setup. In our opinion, one should at least considerably extend the class of initial states of matter in the Poincar\'e patch of de Sitter space and study loop corrections in such strongly perturbed situations. In the present paper we take a different direction: we study loop corrections in a power-law expansion that is close to de Sitter space. Such a background asymptotically behaves as a spatially flat FLRW universe with $a(t)\propto t^{\alpha/(\alpha-1)}$~\cite{AbbottWise1984,LucchinMatarrese1985} (or $a(\eta) \propto \frac{1}{\eta^{\alpha}}$ in terms of the conformal time) and approaches de Sitter space as $\alpha\rightarrow1$. Power-law inflation can arise as an attractor in scalar-field cosmology with an exponential potential~\cite{Halliwell1987}. Our background breaks the de Sitter symmetry and, as we show below, this leads to a more considerable infrared behaviour of the loop corrections: their growth becomes power-law rather than logarithmic in conformal time.

 \section{Eternal expansion metric}
We consider scalar field theory with the action:
\begin{equation}
    S=\int d^Dx \sqrt{g}\Bigg[\frac{1}{2}g^{\mu\nu}\partial_{\mu}\phi \partial_{\nu}\phi - \frac{1}{2}m^2 \phi^2 - \frac{\lambda}{3!} \, \phi^3\Bigg],
\end{equation}
in a background metric:

\begin{equation}
    ds^2=\Omega^2(\eta)\Big[d\eta^2-d\bm{x}^2\Big],\quad \Omega(\eta)=1+\frac{1}{\left(H\eta\right)^{\alpha}}, \quad \eta\in [+\infty,0], \quad \alpha > 1,
\end{equation}
which describes eternal expansion. The constant $H$ sets the curvature scale. The physical Hubble parameter in this metric is
 \beq\label{eq:physical_hubble}
    \mathcal{H}(\eta) = \frac{(H\eta)^{\alpha}}{\Big[1+(H\eta)^{\alpha}\Big]^{2}}\cdot \frac{\alpha}{\eta} \;.
 \eeq
 At past infinity $\eta \rightarrow +\infty$, the metric is flat. At the same time as $\eta \rightarrow 0+$:
\begin{equation}
    ds^2 \simeq  \frac{1}{(H\eta)^{2\alpha}}\Big[d\eta^2 - d\bm{x}^2\Big].
\end{equation}
Then, introducing the ``proper'' time $Ht = \frac{1}{\alpha-1}\frac{1}{(H\eta)^{\alpha-1}}$, we obtain the asymptotic metric as follows:
\begin{equation}
    ds^2 \simeq dt^{2} - \left[(\alpha-1)H t\right]^{\frac{2\alpha}{\alpha-1}}d\bm{x}^2, \quad \text{as} \quad t \rightarrow +\infty,
\end{equation}
which is a metric of Friedmann--Lema\^itre--Robertson--Walker type. When $\alpha=1$ we get the asymptotic behavior as in de Sitter space-time in expanding Poincare patch. Another critical case is when $\alpha\rightarrow+\infty$, then $\Omega(\eta)\simeq 1+e^{h\eta}$, this case was considered in our previous work \cite{AkhmedovAnokhinKazarnovskii2024}. Similar situation without flat start or equivalently future Rindler wedge for fields of arbitrary mass was considered in \cite{Akhmedov:2021agm}.

\subsection{Mode expansion and canonical quantization}
 
The field operator is expanded over the ladder operators as follows:
\begin{equation}\label{eq:mode_expansion}
    \hat{\phi}(\eta,\bm{x})=\int \frac{d^{D-1}\bm{p}}{(2\pi)^{D-1}}\Big[\hat{a}_{\bm{p}}\,e^{i\bm{p}\bm{x}}f_p(\eta)+\hat{a}^{\dagger}_{\bm{p}}\,e^{-i\bm{p}\bm{x}}f^{*}_p(\eta)\Big],
\end{equation}
\begin{equation}\label{eq:f_chi}
    f_p(\eta)=\Omega^{\frac{2-D}{2}}(\eta)\,\chi_p(\eta).
\end{equation}
The function $\chi_p(\eta)$ satisfies
\begin{equation}\label{EOM}
    \partial^2_{\eta}\;\chi_p+\left(p^2+m^2\Omega^2(\eta)-\frac{\partial_{\eta}^2\;\Omega^{\frac{D-2}{2}}(\eta)}{\Omega^{\frac{D-2}{2}}(\eta)}\right)\chi_p \;= \;\partial^2_{\eta}\chi_p + \omega^2_{\text{eff}}(\eta)\chi_p \; = \; 0\;,
\end{equation}
which for the metric under consideration is
\begin{equation}\label{EOM_explicit}
    \partial^{2}_{\eta}\;\chi_p+\left(p^2+m^2\Big(1+\frac{1}{(H\eta)^{\alpha}}\Big)^2-\frac{\beta}{\eta^2}\,\frac{(H\eta)^{-\alpha}}{1+(H\eta)^{-\alpha}}\left[\alpha+1+(\beta-\alpha)\frac{(H\eta)^{-\alpha}}{1+(H\eta)^{-\alpha}}\right]\right)\chi_p=0,
\end{equation}
where $\beta\equiv\frac{\alpha(D-2)}{2}$.

The canonical momentum is defined with respect to the physical time direction. Since $\eta$ decreases towards the future, it reads
\begin{equation}
    \hat{\pi}(\eta,\bm{x})=-\,\Omega^{D-2}(\eta)\,\partial_{\eta}\hat{\phi}(\eta,\bm{x}).
\end{equation}
We impose the canonical commutation relations
\begin{equation}
    \Big[\hat{\phi}(\eta,\bm{x}),\hat{\pi}(\eta,\bm{y})\Big]=i\,\delta^{(D-1)}(\bm{x}-\bm{y}),\quad
    \Big[\hat{a}_{\bm{p}},\hat{a}^{\dagger}_{\bm{q}}\Big]=(2\pi)^{D-1}\delta^{(D-1)}(\bm{p}-\bm{q}),\quad
    \Big[\hat{a}_{\bm{p}},\hat{a}_{\bm{q}}\Big]=0.
\end{equation}
They are compatible with (\ref{eq:mode_expansion}) if the modes obey the Wronskian condition
\begin{equation}\label{eq:wronskian}
    f_p\partial_{\eta}f^{*}_p-f^{*}_p\partial_{\eta}f_p=-\,i\,\Omega^{2-D}(\eta),
    \quad\text{or}\quad
    \chi_p\partial_{\eta}\chi^{*}_p-\chi^{*}_p\partial_{\eta}\chi_p=-\,i .
\end{equation}

For every $\alpha>1$ the mass term dominates over the ``curvature'' term in the infinite future. However, for sufficiently small momenta there is a period of time, which becomes longer as $m\rightarrow0$, when the IR modes are ``under'' the potential. During this period they are combinations of real growing and decaying functions of time, which could lead to a significant growth of the number of produced particles. We therefore consider two approximate cases.
 
\begin{figure}[t]
    \centering
    \def\svgwidth{\textwidth}
    \includegraphics[width=0.7\linewidth]{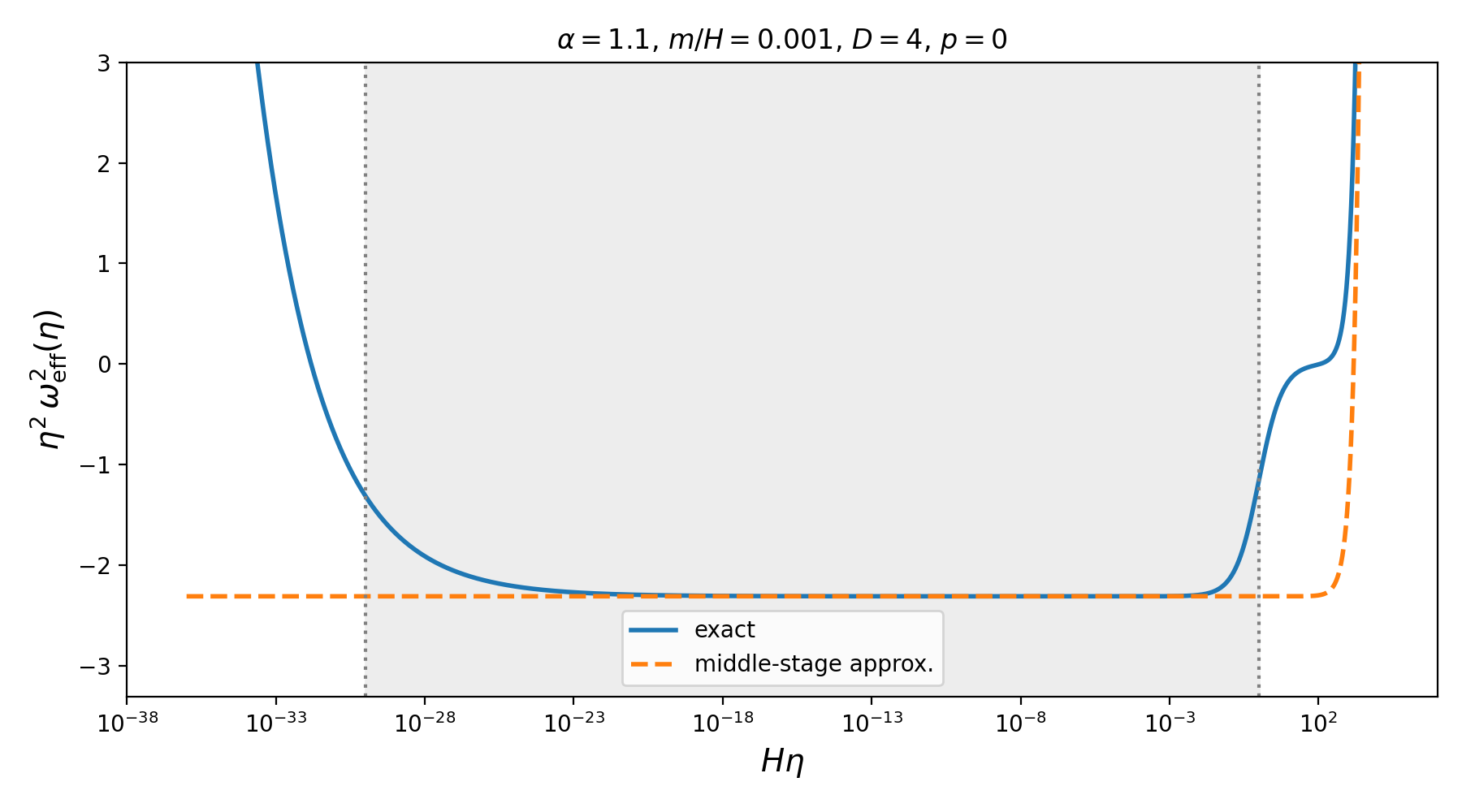}
    \caption{Middle stage approximation vs. exact potential in Klein-Gordon equation.}
    \label{fig:middle_stage}
\end{figure}

At the middle stage of the expansion, $(H\eta)^{-\alpha}\gg1$, we keep only the curvature term and the regulating mass:
\begin{equation}\label{mid}
    \ddot{\chi}_p+\left(p^2+m^2-\frac{\beta(\beta+1)}{\eta^{2}}\right)\chi_p\approx 0.
\end{equation}
The $m^2$ term cannot be neglected here because it plays the role of the IR regulator of the loop integrals. The middle stage approximately starts at $\eta_s\simeq 1/H$ and ends at $\eta_e\simeq \eta_s\left(\frac{m}{H}\right)^{\frac{1}{\alpha-1}}\ll\eta_s$. See the comparison of the approximation (\ref{mid}) with the exact potential as in (\ref{EOM_explicit}) in Fig.~\ref{fig:middle_stage}.
 
At the late stage the mass term dominates:
\begin{equation}\label{late}
    \ddot{\chi}_p+\left(p^2+\frac{m^2}{(H\eta)^{2\alpha}}\right)\chi_p\approx 0.
\end{equation}
Here $p^2$ can be neglected, as it does not affect the leading asymptotics of the solution.

\subsection{Middle stage of the expansion or ``curvature domination''}
 
For the free massless scalar propagator on a background with constant deceleration, see~\cite{JanssenEtAl2008}. The solutions of (\ref{mid}) are expressed through the Bessel functions:
\begin{equation}\label{eq:bessel_sol}
    \chi_p(\eta)\approx C_1\,\eta^{1/2}J_{\nu}(\omega_p\eta)+C_2\,\eta^{1/2}Y_{\nu}(\omega_p\eta),
\end{equation}
\begin{equation}
    \nu=\sqrt{\beta(\beta+1)+\tfrac14}=\beta+\frac12=\frac{\alpha(D-2)+1}{2},\qquad \omega_p=\sqrt{p^2+m^2}.
\end{equation}
Since $W[J_\nu,Y_\nu](z)=2/(\pi z)$, the condition (\ref{eq:wronskian}) gives
\begin{equation}\label{eq:C_constraint}
    \text{Im}\Big\{C_1^{*}C_2\Big\}=\frac{\pi}{4}.
\end{equation}
 
For non-integer $\nu$ the small-argument asymptotics are
\begin{equation}\label{eq:chi_asympt_general}
    \chi_p(\eta)\simeq \eta^{1/2}\left[B_+(p)\sum_{0\leq n<\nu}\frac{\Gamma(\nu-n)}{n!\,\Gamma(\nu)}\Big(\frac{\omega_p\eta}{2}\Big)^{2n-\nu}+B_-(p)\Big(\frac{\omega_p\eta}{2}\Big)^{\nu}\right],\quad\text{as}\quad \eta\rightarrow0+,
\end{equation}
where only the terms of the growing solution that exceed the decaying one are kept. As all the summands in the sum over $n$ in (\ref{eq:chi_asympt_general}) are real, only the leading term in this sum $n=0$ can be kept for the following approximations of the loop integrals, as long as they involve the relative phase between the different terms of the asymptotic:
\beq\label{eq:chi_approx}
     \chi_p(\eta)\simeq \eta^{1/2}\left[B_+(p)\left(\frac{\omega_p \eta}{2}\right)^{-\nu} + B_-(p)\left(\frac{\omega_p \eta}{2}\right)^{\nu}  \right].
\eeq
The coefficients are
\begin{equation}
    B_+=-\frac{\Gamma(\nu)}{\pi}\,C_2,\qquad B_-=\frac{C_1+C_2\cot\nu\pi}{\Gamma(\nu+1)}.
\end{equation}
The relations (\ref{eq:wronskian}) and (\ref{eq:C_constraint}) imply
\begin{equation}\label{eq:B_constraint}
    \text{Im}\Big\{B_+^{*}(p)B_-(p)\Big\}=\frac{1}{4\nu}.
\end{equation}
As far as we talk about equation (\ref{mid}), $B_+$ and $B_-$ are just numbers, but in the whole problem they can depend on the momentum $p$. We do not specify these coefficients, i.e.\ the in-state of the scalar field, beyond the constraint (\ref{eq:B_constraint}). This is not a problem, since we consider only IR modes, while UV modes do not perceive the curvature. The infrared sensitivity to an earlier stage of expansion has also been studied by matching modes across the transition~\cite{JanssenProkopec2011}.
 
\section{Loop corrections}
 
We use the Schwinger--Keldysh formalism. The tree-level propagators and their diagrammatic representations are
\begin{equation}\label{eq:propagators_def}
\begin{aligned}
    & G^K_0(\eta_1,\bm{x}_1|\eta_2,\bm{x}_2)\;\;\equiv &\frac{1}{2}\Big\langle\Big\{\hat{\phi}(\eta_1,\bm{x}_1),\hat{\phi}(\eta_2,\bm{x}_2)\Big\}\Big\rangle
     &\;\;= \vcenter{\hbox{\includegraphics[height=1.5em]{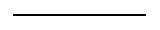}}}
    ,\\
    & G^R_0(\eta_1,\bm{x}_1|\eta_2,\bm{x}_2)\;\;\equiv &\theta(\eta_2-\eta_1)\,\rho(\eta_1,\bm{x}_1|\eta_2,\bm{x}_2)
    &\;\;=\vcenter{\hbox{\includegraphics[height=1.5em]{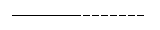}}}
    ,\\
    & G^A_0(\eta_1,\bm{x}_1|\eta_2,\bm{x}_2)\;\;\equiv & -\theta(\eta_1-\eta_2)\,\rho(\eta_1,\bm{x}_1|\eta_2,\bm{x}_2)
     &\;\;= \vcenter{\hbox{\includegraphics[height=1.5em]{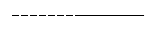}}},
\end{aligned}
\end{equation}
where
\begin{equation}
    \rho(\eta_1,\bm{x}_1|\eta_2,\bm{x}_2)=\Big[\hat{\phi}(\eta_1,\bm{x}_1),\hat{\phi}(\eta_2,\bm{x}_2)\Big]
\end{equation}
is a c-number. The time ordering is reversed with respect to $\eta$: $\theta(t_1-t_2)=\theta(\eta_2-\eta_1)$.
 
At the middle stage, from (\ref{eq:bessel_sol}) and (\ref{eq:C_constraint}), the commutator in momentum space is known exactly:
\begin{equation}
    \rho(k|\eta_1,\eta_2)=-\frac{i\pi}{2}\,\frac{(\eta_1\eta_2)^{1/2}}{\big[\Omega(\eta_1)\Omega(\eta_2)\big]^{\frac{D-2}{2}}}\Big[J_\nu(\omega_k\eta_1)Y_\nu(\omega_k\eta_2)-Y_\nu(\omega_k\eta_1)J_\nu(\omega_k\eta_2)\Big].
\end{equation}
For $\omega_k\eta_{1,2}\ll 1$ this gives
\begin{equation}
    \rho(k|\eta_1,\eta_2)\simeq\frac{i}{2\nu}\,\frac{(\eta_1\eta_2)^{1/2}}{\big[\Omega(\eta_1)\Omega(\eta_2)\big]^{\frac{D-2}{2}}}\left[\Big(\frac{\eta_1}{\eta_2}\Big)^{\nu}-\Big(\frac{\eta_2}{\eta_1}\Big)^{\nu}\right],
\end{equation}
which does not depend on $k$ and on $B_\pm$ after the use of the constraint (\ref{eq:B_constraint}). For the Keldysh propagator:
\begin{equation}
    G^K_0(k|\eta_1,\eta_2)=\text{Re}\Big\{f_k(\eta_1)f^{*}_k(\eta_2)\Big\}\simeq H^{2\beta}\,|B_+|^2\Big(\frac{2}{\omega_k}\Big)^{2\nu}.
\end{equation}
 
\subsection{One-loop correction to the Keldysh propagator}
 
For comparison, the leading two-loop infrared correction to the two-point function in massive quartic theory in de Sitter space was computed in~\cite{AkhmedovPopovSlepukhin2013}. In our cubic theory, the correction to the Keldysh propagator in the first non-vanishing order in $\lambda$ is given by the sunset diagrams, Fig.~\ref{fig:diagrams}:
\begin{figure}[t]
    \centering
    \def\svgwidth{\textwidth}
    \includegraphics[width=\linewidth]{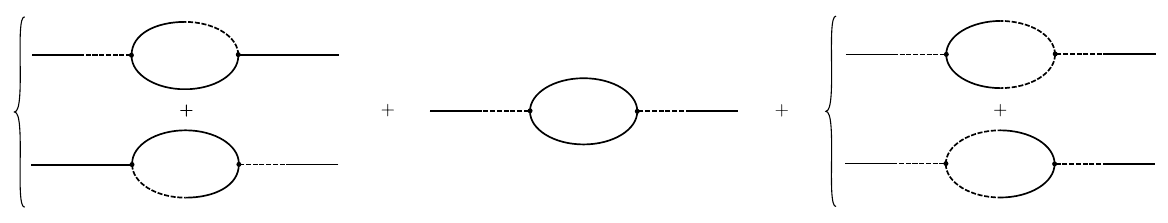}
    \caption{One-loop ``sunset'' corrections to the Keldysh propagator.}
    \label{fig:diagrams}
\end{figure}

\begin{equation}\label{eq:dGK_x}
    \begin{aligned}
        \Delta G^K_{12}=-\lambda^2\int d\eta_3\, d^{D-1}\bm{x}_3\,\Omega^D(\eta_3)\int d\eta_4\, d^{D-1}\bm{x}_4\,\Omega^D(\eta_4)\;\times \\
        \times\;\Bigg[G^K_{13}\left(G^K_{34}G^A_{34}\right)G^A_{42}+G^R_{13}\left(G^R_{34}G^K_{34}\right)G^K_{42}+\frac{1}{8}G^R_{13}\left(G^A_{34}G^A_{34}\right)G^A_{42}\;+\;\\
        +\;\frac{1}{8}G^R_{13}\left(G^R_{34}G^R_{34}\right)G^A_{42}+\frac{1}{2}G^R_{13}\left(G^K_{34}G^K_{34}\right)G^A_{42}\Bigg],
    \end{aligned}
\end{equation}
where all propagators on the right-hand side are tree-level ones, $G_{ij}\equiv G_0(\eta_i,\bm{x}_i|\eta_j, \bm{x}_j)$. Contributions with $G^R_{34}G^A_{34}\propto\theta(\eta_3-\eta_4)\,\theta(\eta_4-\eta_3)$ vanish.
 
In momentum space:
\begin{equation}\label{eq:dGK_k}
    \begin{aligned}
        \Delta G^K(k|\eta_1,\eta_2)=-\lambda^2\int d\eta_3\,\Omega^D(\eta_3)\int d\eta_4\,\Omega^D(\eta_4)\int\frac{d^{D-1}\bm{p}}{(2\pi)^{D-1}}\,\times\\
        \times\Bigg[G^K_{k}(1,3)\,G^K_{p}(3,4)\,G^A_{|\bm{k}-\bm{p}|}(3,4)\,G^A_{k}(4,2)\,+\\
        +G^R_{k}(1,3)\,G^R_{p}(3,4)\,G^K_{|\bm{k}-\bm{p}|}(3,4)\,G^K_{k}(4,2)\,+\\
        +\frac12\,G^R_{k}(1,3)\,G^K_{p}(3,4)\,G^K_{|\bm{k}-\bm{p}|}(3,4)\,G^A_{k}(4,2)\,+\\
        +\frac18\,G^R_{k}(1,3)\Big(G^A_{p}(3,4)\,G^A_{|\bm{k}-\bm{p}|}(3,4)+G^R_{p}(3,4)\,G^R_{|\bm{k}-\bm{p}|}(3,4)\Big)G^A_{k}(4,2)\Bigg],
    \end{aligned}
\end{equation}
where $G_k(i,j)\equiv G_0(k|\eta_i,\eta_j)$.

To study local observables such as the stress-energy tensor during curvature domination, we take the two external points close together within the intermediate stage. We extract the leading contribution to (\ref{eq:dGK_k}) from the region in which both internal times also lie within this stage. In the other regions the integrand oscillates, suppressing their contributions. We obtain

\begin{equation}
    \Delta_1 G^K(k|\eta,\eta)=\frac{2^{4\nu-3}}{(D\alpha-1)^2(\alpha-1)^2}\,\frac{\lambda^2\, m^{D-1-4\nu}}{H^{2(4-D)\alpha}}\;\mathcal{J}_1(\bm{k})\,\frac{1}{\eta^{4(\alpha-1)}},
\end{equation}

\begin{equation}\label{eq:second_keldysh_correction}
    \Delta_2 G^K(k|\eta,\eta)=\frac{2^{4\nu-2}}{(D\alpha-1)\big((D+2)\alpha-3\big)(\alpha-1)^2}\,\frac{\lambda^2\, m^{D-1-2\nu}}{H^{2(4-D)\alpha}}\,\frac{|B_+(k)|^2}{\omega_k^{2\nu}}\;\mathcal{J}_2\,\frac{1}{\eta^{4(\alpha-1)}},
\end{equation}

\begin{equation}
   \text{where}\ \mathcal{J}_1(\bm{k})=\int\frac{d^{D-1}\bm{\xi}}{(2\pi)^{D-1}}\,\frac{|B_+(m\bm{\xi})|^2\,|B_+(\bm{k}-m\bm{\xi})|^2}{\big[\xi^2+1\big]^{\nu}\Big[\big(\bm{\xi}-\frac{\bm{k}}{m}\big)^2+1\Big]^{\nu}},
\end{equation}

\begin{equation}
   \text{and} \ \mathcal{J}_2=\int\frac{d^{D-1}\bm{\xi}}{(2\pi)^{D-1}}\,\frac{|B_+(m\bm{\xi})|^2}{\big[\xi^2+1\big]^{\nu}},
\end{equation}
Where $\Delta_1G^K$ is a leading contribution from the last three diagrams, and $\Delta_2G^K$ is a contribution from the  first two diagrams from the Fig. \ref{fig:diagrams}.  Thus $ \Delta G^K(k|\eta,\eta) =  \Delta_1 G^K(k|\eta,\eta) +  \Delta_2 G^K(k|\eta,\eta)$. The loop corrections grow as a power during the intermediate stage, whereas the corresponding growth in the expanding Poincar\'e patch of de Sitter space is logarithmic. The exponent is independent of the spacetime dimension $D$ and is independent of $\alpha$ when expressed in terms of the cosmological time $t$: $\Delta G^K \sim t^4$. Let us stress here one more time that the growth occurs within the intermediate stage, where the curvature dominates the equation of motion for the fields.

\subsection{Tadpole loops and modified equation of motion}
Local tadpole diagrams are often omitted from discussions of secular growth for massive fields. Related time-dependent contributions have been studied for a self-interacting scalar in de Sitter space and for a spectator Higgs field during power-law inflation~\cite{BrunierEtAl2005,GlavanProkopec2023}. In our model, tadpoles enter the one-loop corrections of the Keldysh and retarded propagators in the same way:
\begin{equation}\label{taddiag}
    \begin{aligned}
        &\Delta_{\rm tad}G^{K}_{12} = -\frac{\lambda^2}{2}\int d\eta_3\, d^{D-1}\bm{x}_3\,\Omega^D(\eta_3)\int d\eta_4\, d^{D-1}\bm{x}_4\,\Omega^D(\eta_4)\times \\
        & \times\left[G_{13}^{R}G_{34}^{R}G_{44}^{K}G_{42}^{K} + G_{13}^{K}G^{R}_{34}G_{44}^{K}G_{42}^{A}\right], \\
        &\Delta_{\rm tad}G^{R/A}_{12} = -\frac{\lambda^2}{2}\int d\eta_3\, d^{D-1}\bm{x}_3\,\Omega^D(\eta_3)\int d\eta_4\, d^{D-1}\bm{x}_4\,\Omega^D(\eta_4)\times \\
        & \times\left[G_{13}^{R/A}G_{34}^{R}G_{44}^{K}G_{42}^{R/A}\right].
    \end{aligned}
\end{equation}

\begin{figure}
    \centering
    \def\svgwidth{\textwidth}
    \includegraphics[width=0.7\linewidth]{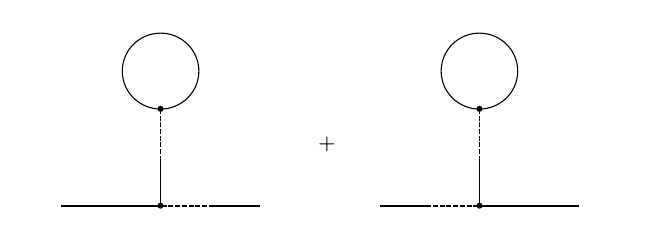}
    \caption{Tadpole diagrams.}
    \label{fig:tadpoles}
    \hfill    
\end{figure}

The small coupling might therefore suggest that these diagrams can be neglected, as it happens, for instance, for massive fields in de Sitter space as well. A direct calculation, however, shows that they grow and that the leading correction is of the same order as the contribution $\Delta_2 G^K$ (\ref{eq:second_keldysh_correction}):
\begin{equation}\label{tadcorr}
\Delta_{\rm tad}G^K(k|\eta,\eta)\simeq
\frac{2^{4\nu-3}}
{(D\alpha-1)\big[(D+2)\alpha-3\big](\alpha-1)^2}
\frac{\lambda^2\,m^{D-1-2\nu}}{H^{2(4-D)\alpha}}\,
\frac{|B_+(k)|^2}{\omega_k^{2\nu}}\,
\mathcal J_2\,
\frac{1}{\eta^{4(\alpha-1)}} .
\end{equation}

\begin{equation}
\Delta_{\rm tad}G^K(k|\eta_e,\eta_e)
\simeq
\frac{2^{4\nu-3}\lambda^2}
{(D\alpha-1)\big[(D+2)\alpha-3\big](\alpha-1)^2}
\,H^{\,4\beta}\,m^{\,D-5-2\nu}\,
\frac{|B_+(k)|^2}{\omega_k^{2\nu}}\,
\mathcal J_2 .
\end{equation}
The loop corrections that grow in time enter both the correction to the Keldysh propagator, which is responsible for the change in the state of the system, and the effective equation of motion for the fields, which modifies the modes used in the loop calculations. This raises a natural question: which diagrams describe the evolution of the state, and which modify only the modes and thus describe a change in the Fock space ground state? This distinction does not affect the growth of the Keldysh propagator. In either case, observables constructed from it, such as the stress-energy tensor, will grow. The distinction does matter for resummation, which lies beyond the scope of this work.

At one-loop level, the modified equation of motion has the form as follows from (\ref{taddiag})-(\ref{tadcorr}):

\begin{equation}\label{EOMM}
\begin{aligned}
    \partial^2_{\eta}\;\chi_p+\left(p^2+m^2\Omega^2(\eta)-\frac{\partial_{\eta}^2\;\Omega^{\frac{D-2}{2}}(\eta)}{\Omega^{\frac{D-2}{2}}(\eta)}+\Gamma\cdot\frac{\lambda^2 H^{2(\beta-\alpha)}}{m^{2\nu-D+1}}\frac{1}{\eta^{2(\alpha-1)}}\Omega^2(\eta)\right)\chi_p  \; \approx \; 0\;,
    \\
    \Gamma = -\frac{2\nu}{2(\alpha-1)(D\alpha-1)}\;.
\end{aligned}
\end{equation}

Our approximation for the modes (\ref{mid}) is valid if $\Gamma\cdot \lambda^2 H^{2(\beta-\alpha)}m^{D-1-2\nu}\eta^{-2 (\alpha-1)}\equiv V(\eta)$ is negligible compared with $m^2$ throughout the middle stage of expansion. We estimate its maximum value at the end of this stage:
 \begin{equation}
     V(\eta)\Big|_{\text{max}}\;\sim\; \frac{\lambda^2}{(\alpha-1)}\left(\frac{H}{m}\right)^{\alpha(D-2)}m^{D-4}
 \end{equation}
up to a numerical constant (we preserve the factor of $\alpha-1$ as we keep in mind the limit $\alpha\to 1$). The relevant ratio is
 \begin{equation}\label{EOMcorrdiv}
     \frac{V(\eta)\Big|_{\text{max}}}{m^2}\;\sim\;  \frac{\lambda^2}{(\alpha-1)}\left(\frac{H}{m}\right)^{\alpha(D-2)}m^{D-6}\;.
 \end{equation}
Keeping the powers of the dimensionful quantities explicit, we estimate the correction relative to the tree-level Keldysh propagator and obtain
\begin{equation}
    \frac{\Delta G^K}{G^K_0}\;\sim \;\frac{\lambda^2}{(\alpha-1)^2} \frac{1}{m^{(\alpha-1)(D-2)}}H^{\alpha(D-6)}\frac{1}{\eta^{4(\alpha-1)}}\;,
\end{equation}
where $\Delta G^K$ is the whole correction summing all the one-loop corrections. This ratio reaches its maximum at the end of the intermediate stage, where its characteristic value is

\begin{equation}\label{Keldcorrdiv}
    \frac{\Delta G^K}{G^K_0}\Bigg|_{\text{max}}\;\sim \; \frac{\lambda^2}{(\alpha-1)^2} \left(\frac{H}{m}\right)^{\alpha(D-2)}m^{D-6}\;.
\end{equation}
These secularly growing contributons become relevant under the condition that the ratio (\ref{Keldcorrdiv}) is of order unity, i.e.,
\begin{equation}
\frac{\lambda^2}{(\alpha-1)^2} \left(\frac{H}{m}\right)^{\alpha(D-2)}m^{D-6}\;\sim \;1\;.
\end{equation}
The relative correction to the equation of motion in (\ref{EOMcorrdiv}) can then be made arbitrarily small by taking $\alpha$ sufficiently close to unity:
 \begin{equation}
     \frac{ V(\eta)\Big|_{\text{max}}}{m^2}\;\sim \;\alpha-1 \; .
 \end{equation}
Thus, for sufficiently rapid expansion, there is a range of parameters in which secular corrections to the Keldysh propagator become appreciable while the tree-level mode approximation remains valid.

\subsection{Vertex corrections}
Vertex corrections can be important for light fields even in pure de Sitter space~\cite{AkhmedovEtAl2017} in some prospect. However, as was shown in \cite{AkhmedovLapushkinSadekov2025}, the loop corrections to the multi-point functions do not exhibit large contributions in de Sitter space even for light massive fields. In this section, we make a remark that this situation changes for an expansion of a generic form. Specifically, consider the three-point function and its one-loop correction as on the Fig.~\ref{fig:vertex_correction}. At tree level (the left diagram on the figure) it has the following form:
\begin{figure}[t]
    \centering
    \def\svgwidth{\textwidth}
    \includegraphics[width=0.5\linewidth]{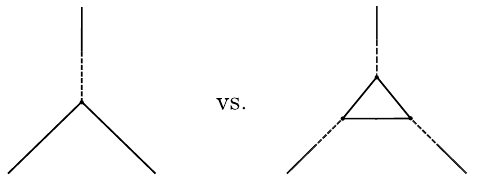}
    \caption{Tree-level three-point function vs. its characterictic one-loop correction.}
    \label{fig:vertex_correction}
\end{figure}
\begin{equation}
\begin{aligned}
     I_0(p,q,l,\eta_1,\eta_2,\eta_3)=\lambda\int d\eta_4\;\Omega^D(\eta_4)\;\times
     \\
     \times\;\Big[G_{p}^A(4,1)G_{q}^K(4,2)G_{l}^K(4,3)+G_{p}^K(4,1)G_{q}^A(4,2)G_{l}^K(4,3)+G_{p}^K(4,1)G_{q}^K(4,2)G_{l}^A(4,3)\Big].
\end{aligned}
\end{equation}
In what follows we take the external times to be close, $\eta_1\simeq\eta_2\simeq\eta_3\simeq\eta$, and consider the middle stage of the expansion, $\eta_e < \eta < \eta_s$. In Fourier space we obtain
\begin{equation}
 \begin{aligned}
     I_0(p,q,l,\eta_1,\eta_2,\eta_3)=\lambda H^{4\beta}2^{4\nu}|B_+|^4\int_{\eta_s}^{\eta} d\eta_4\;\Omega^D(\eta_4)\Omega^{\frac{2-D}{2}}(\eta)\Omega^{\frac{2-D}{2}}(\eta_4)\eta^{\frac{1}{2}}\eta_4^{\frac{1}{2}}\;\times
     \\
     \times\;\bigg[\left(\frac{\eta_4}{\eta}\right)^{\nu}-\left(\frac{\eta}{\eta_4}\right)^{\nu}\bigg]\cdot    
      \Bigg[\frac{1}{\omega_q^{2\nu}\omega_{l}^{2\nu}}+\frac{1}{\omega_l^{2\nu}\omega_{p}^{2\nu}}+\frac{1}{\omega_p^{2\nu}\omega_{q}^{2\nu}}\Bigg].
 \end{aligned}
\end{equation}
After the integration over the internal time one can extract the leading contribution to the tree-level value of this three-point function:
\begin{equation}
\begin{aligned}
I_0(p,q,l,\eta,\eta,\eta)
&\simeq
\frac{\lambda\,2^{4\nu}|B_+|^4}
     {2(\alpha-1)(D\alpha-1)}
\frac{H^{4\beta-2\alpha}}{\eta^{2(\alpha-1)}}\cdot
\left(
\frac{1}{\omega_q^{2\nu}\omega_l^{2\nu}}
+\frac{1}{\omega_l^{2\nu}\omega_p^{2\nu}}
+\frac{1}{\omega_p^{2\nu}\omega_q^{2\nu}}
\right).
\end{aligned}
\end{equation}
The correction to the three-point function under consideration has the form (the right diagram on the Fig.~\ref{fig:vertex_correction}):
\begin{equation}
\begin{aligned}
    \Delta I(p,q,l,\eta_1,\eta_2,\eta_3)=\lambda^3\int d\eta_4d\eta_5d\eta_6\;\Omega^D(\eta_4)\Omega^D(\eta_5)\Omega^D(\eta_6)\;\times
    \\
    \times\;\int\frac{d^{D-1}\bm{k}}{(2\pi)^{D-1}}
     \;G^A_{q}(5,2)G^A_{p}(4,1)G^A_{l}(6,3)G^K_{|\bm{k}+\bm{q}|}(5,4)G^K_{k}(6,5)G^K_{|\bm{k}-\bm{l}|}(4,6),
\end{aligned}
\end{equation}
which can be estimated as
\begin{equation}
\begin{aligned}
    \Delta I(p,q,l,\eta_1,\eta_2,\eta_3)\;=\;\lambda^3 H^{6\beta}|B_+|^62^{6\nu}\int\frac{d^{D-1}\bm{k}}{(2\pi)^{D-1}}\frac{1}{\omega_k^{2\nu}\omega_{k+q}^{2\nu}\omega_{k-l}^{2\nu}}\;\times
    \\   \times\;\int_{\eta_s}^{\eta}d\eta_4d\eta_5d\eta_6\;\Omega^{D+\frac{2-D}{2}}(\eta_4)\Omega^{D+\frac{2-D}{2}}(\eta_5)\Omega^{D+\frac{2-D}{2}}(\eta_6)\Omega^{\frac{6-3D}{2}}(\eta)\;\eta^{\frac{3}{2}}\eta_4^{\frac{1}{2}}\eta_5^{\frac{1}{2}}\eta_6^{\frac{1}{2}}\;\times
    \\   
    \times\;\bigg[\left(\frac{\eta_4}{\eta}\right)^{\nu}-\left(\frac{\eta}{\eta_4}\right)^{\nu}\bigg]\bigg[\left(\frac{\eta_5}{\eta}\right)^{\nu}-\left(\frac{\eta}{\eta_5}\right)^{\nu}\bigg]\bigg[\left(\frac{\eta_6}{\eta}\right)^{\nu}-\left(\frac{\eta}{\eta_6}\right)^{\nu}\bigg]\;.
\end{aligned}
\end{equation}
Then the direct calculation analogous to the previous section gives (we also assume the momentum conservation $\bm{p}+\bm{q}+\bm{l} = \bm{0}$ below):
\begin{equation}
\Delta I(p,q,l,\eta,\eta,\eta)
\simeq
-\frac{\lambda^3\,2^{6\nu}|B_+|^6(2\nu)^3}
      {[2(\alpha-1)(D\alpha-1)]^3}
\,H^{3\alpha(D-4)}m^{D-1-6\nu}
\,\frac{\mathcal J_3(\bm q,\bm l)}{\eta^{6(\alpha-1)}}\;,
\end{equation}
\begin{equation}
\mathcal J_3(\bm q,\bm l)
=
\int\frac{d^{D-1}\bm\xi}{(2\pi)^{D-1}}\,
\frac{1}{
    (1+\xi^2)^\nu
    \bigl(1+|\bm\xi+\bm q/m|^2\bigr)^\nu
    \bigl(1+|\bm\xi-\bm l/m|^2\bigr)^\nu}\;.
\end{equation}
Now it is easy to see that the ratio of the selected one-loop correction to the tree-level three-point function behaves in the same way as for the Keldysh propagator (\ref{Keldcorrdiv}):
\begin{equation}
\begin{aligned}
\frac{\Delta I}{I_0}
\;\sim\;
\frac{\lambda^2\,2^{2\nu}|B_+|^2}
     {[2(\alpha-1)(D\alpha-1)]^2}
\frac{H^{\alpha(D-6)}}
     {m^{(\alpha-1)(D-2)}\,\eta^{4(\alpha-1)}}\cdot
\frac{\mathcal J_3(\bm q,\bm l)}
{\displaystyle
 \left(\frac{m^2}{\omega_q\omega_l}\right)^{2\nu}
+\left(\frac{m^2}{\omega_l\omega_p}\right)^{2\nu}
+\left(\frac{m^2}{\omega_p\omega_q}\right)^{2\nu}}.
\end{aligned}
\end{equation}
At the end of the intermediate stage, $\eta_e\simeq \frac{1}{H}\left(\frac{m}{H}\right)^{\frac{1}{\alpha-1}}$, so

\begin{equation}
\frac{\Delta I}{I_0}\; \sim \;\frac{\lambda^2 H^{\alpha(D-6)}}
     {(\alpha-1)^2m^{(\alpha-1)(D-2)}\,\eta_e^{4(\alpha-1)}}\;
    \sim \; \frac{\lambda^2}{(\alpha-1)^2} \left(\frac{H}{m}\right)^{\alpha(D-2)}m^{D-6}.
\end{equation}
Thus, at fixed $\bm q/m$ and $\bm l/m$, the ratio $\Delta I/I_0$ grows as $\eta^{-4(\alpha-1)}$. By the end of the intermediate stage it contains the same combination of the parameters of the problem $\lambda$, $H$ and $m$ as in $\Delta G^K/G^K_0$. This observation suggests that the system of Dyson-Scwinger equations which resum the leading growing in time loop corrections will be qualitatively different from the corresponding procedure in de Sitter space \cite{AkhmedovLapushkinSadekov2025, Akhmedov:2013vka}.

\section{Conclusion and acknowledgements}
We have computed the leading one-loop infrared corrections to the equal-time Keldysh propagator and to a representative contribution to the three-point function of a light scalar field during power-law expansion. During the curvature-dominated stage, both corrections grow relative to their tree-level values as $t^4$, where $t$ is cosmological time. The exponent is independent of the spacetime dimension $D$ and of the expansion parameter $\alpha$. In particular, when the ratio in Eq.~\eqref{Keldcorrdiv} is of order unity and $\alpha\to 1$, the loop contributions can become comparable to their tree-level counterparts by the end of this stage, while the relative correction to the mode equation in Eq.~\eqref{EOMcorrdiv} is only of order $\alpha-1$. The mode functions used in the loop integrals thus remain a self-consistent approximation even as the correlators enter the regime in which secular corrections require resummation.

The power-law growth found here, together with the enhancement of the vertex correction, suggests that the Dyson--Schwinger equations governing the leading infrared contributions will differ qualitatively from those obtained for logarithmic growth in the expanding Poincar\'e patch of de Sitter space. Deriving and solving the coupled equations for propagators and vertices is a natural next step. Since both the geometry and the quantum state of the early Universe may have departed from the idealization of exact de Sitter space in the Bunch--Davies vacuum, such models also provide a setting in which to determine how secular growth affects the expectation value of the stress-energy tensor and its backreaction on the expanding background.

We would like to acknowledge valuable discussions with Emil T. Akhmedov during the work on this paper. This work was supported by the grant No. 26-12-00330 from the Russian Science
Foundation (RSF).
\bibliographystyle{unsrturl}
\bibliography{bibliography}
\end{document}